\pdfoutput=1
\documentclass[conference,9pt]{IEEEtran}

\usepackage{cite}
\usepackage{amsmath,amssymb}
\usepackage{graphicx}
\usepackage{booktabs}
\usepackage{multirow}
\usepackage{microtype}
\usepackage{xcolor}
\usepackage{tikz}
\usetikzlibrary{arrows.meta}
\usepackage[linesnumbered,ruled,vlined]{algorithm2e}
\PassOptionsToPackage{hyphens}{url}
\usepackage{hyperref}
\hypersetup{
    pdftitle = {LogiClose: Timing-Guided Logic Restructuring for Post-Route Timing Closure in 3D ICs},
    pdfauthor = {Shuo Ren, Libo Shen, Bohao Li, Yaohui Han, Yuntao Lu, Junying Huang, Rongliang Fu, Bei Yu, Tsung-Yi Ho},
    pdfkeywords = {Timing closure, logic restructuring, physical design, tool integration, 3D IC},
    colorlinks = true,
    citecolor  = blue,
    linkcolor  = blue,
    urlcolor   = blue,
}
\usepackage{enumitem}
\usepackage[nameinlink]{cleveref}
\crefformat{equation}{(#2#1#3)}\Crefformat{equation}{(#2#1#3)}
\usepackage{etoolbox}
\makeatletter
\def\@IEEEauthorblockconfadjspace{-1em}
\patchcmd{\section}{\scshape}{\bfseries}{}{\PackageError{main}{Section heading patch failed}{Check the IEEEtran section definition.}}
\patchcmd{\@makecaption}{\\{\normalfont\footnotesize\scshape #2}}{:\nobreakspace{\normalfont\footnotesize\scshape #2}}{}{\PackageError{main}{Table caption patch failed}{Check the IEEEtran makecaption definition.}}
\patchcmd{\@makecaption}{\scshape}{\upshape}{}{\PackageError{main}{Table caption font patch failed}{}}
\patchcmd{\@makecaption}{\addvspace{0.5\baselineskip}}{}{}{\PackageError{main}{Table caption spacing patch failed}{}}
\def\@IEEEtablecaptionsepspace{\vskip 2pt\relax}
\renewcommand{\footnoterule}{\kern-3pt
  \hrule width 4pc height .4pt
  \kern2.6pt
}
\newcommand{\unindentedfootnote}[1]{\begingroup
  \long\def\@makefntext##1{\noindent\hbox{\@makefnmark}##1}\footnote{#1}\endgroup
}
\makeatother
\newcommand{\experimenttablefont}{\fontsize{6}{6.6}\selectfont
  \renewcommand{\arraystretch}{1}\setlength{\tabcolsep}{0.4pt}\setlength{\aboverulesep}{0.8pt}\setlength{\belowrulesep}{0.8pt}\setlength{\cmidrulesep}{0.8pt}\setlength{\heavyrulewidth}{0.5pt}\setlength{\lightrulewidth}{0.3pt}\setlength{\cmidrulewidth}{0.3pt}}
\setlist[itemize]{leftmargin=10pt,itemsep=1pt,topsep=2pt,parsep=0pt}
\newcommand{\system}{LogiClose}
\newcommand{\engine}{\text{TaiWei}}
\newcommand{\wns}{WNS}
\newcommand{\hbt}{HBT}

\begin{document}

\title{LogiClose: Timing-Guided Logic Restructuring\\
for Post-Route Timing Closure in 3D ICs}

\author{\IEEEauthorblockN{Shuo Ren\textsuperscript{1}, Libo Shen\textsuperscript{1},
    Bohao Li\textsuperscript{1}, Yaohui Han\textsuperscript{1}, Yuntao Lu\textsuperscript{1},\\
    Junying Huang\textsuperscript{2}, Rongliang Fu\textsuperscript{1,*},
    Bei Yu\textsuperscript{1}, and Tsung-Yi Ho\textsuperscript{1}}
  \IEEEauthorblockA{\textsuperscript{1}The Chinese University of Hong Kong, Hong Kong SAR, China\\
    \textsuperscript{2}Institute of Computing Technology, Chinese Academy of Sciences, Beijing, China}}

\IEEEoverridecommandlockouts
\IEEEaftertitletext{\vspace{-\baselineskip}}
\maketitle
\thispagestyle{plain}
\pagestyle{plain}

\begin{abstract}
Conventional post-route timing repair primarily relies on gate sizing and buffering, leaving structural timing bottlenecks beyond the reach of electrical optimization. In face-to-face 3D ICs, addressing these bottlenecks through logic restructuring is challenging, as the actual timing impact of a rewrite can only be determined after rerouting, which may alter shared loads and inter-tier connections. We present LogiClose\unindentedfootnote{Code is available at \url{https://anonymous.4open.science/r/LogiClose-artifact/}.\\
    \textsuperscript{*}Corresponding author: Rongliang Fu
    (\href{mailto:rlfu@cse.cuhk.edu.hk}{rlfu@cse.cuhk.edu.hk})}, a timing-guided framework for post-route local logic restructuring. LogiClose constructs an arrival-profile context that captures input arrival times, shared loads, placement, and tier information within a critical cone. Guided by this context, an LLM-based agentic engine proposes functionally equivalent local rewrites. Each proposal is then evaluated by the timing-closure flow through matched identity replay, fresh parasitic extraction, signoff timing, and equivalence checking, so that an edit is accepted only after it passes routed timing and equivalence checks.
Across eight routed face-to-face 3D design--technology cases in Nangate45 and ASAP7, LogiClose improves signoff WNS over post-route repair on every case, by up to 45\,ps, raising maximum frequency by up to 5.0\,\% and removing up to 24\,\% of the violation that repair leaves, while OpenROAD's restructuring degrades timing. Ablation results further show that removing the arrival-profile context reduces the timing gain over repair by approximately half, highlighting its importance in guiding effective logic restructuring.
\end{abstract}


\section{Introduction}

As Moore's law slows, three-dimensional integrated circuits (3D ICs) offer a promising path to continued improvements in performance and energy efficiency~\cite{zhao2025toward,lu2017tsv}. Fine-pitch hybrid bonding makes face-to-face (F2F) stacking attractive for distributing logic across two tiers~\cite{beyne2017scalable,pentapati2023pin}. However, realizing the performance benefits of 3D integration requires addressing the timing bottlenecks that remain after routing~\cite{pentapati2023pin}. Conventional post-route physical repair primarily relies on gate sizing and buffering, which improve electrical characteristics but may leave critical logic dependencies unchanged. Local logic restructuring offers a complementary approach by replacing a combinational region with an equivalent structure better suited to its timing conditions~\cite{jiang1997post,brenner2022delay}.

Physical information provides important guidance for selecting alternative logic structures. Post-layout restructuring and timing-driven rewiring have demonstrated that logic implementations can be adapted to their physical and timing conditions~\cite{jiang1997post,chang1997postlayout,chang2007safe}.
In particular, arrival-driven restructuring~\cite{werber2007timing,brenner2022delay} exploits differences in input arrival times to reduce the logic dependency of late-arriving signals, while placement-aware resynthesis~\cite{pu2024lesyn,jiang2026timing,fang2026layout} incorporates physical information into logic selection. However, existing approaches largely rely on predefined restructuring strategies or timing estimates available before detailed routing. They also target 2D designs, whereas existing 3D post-route flows close timing only through sizing, buffering, and tier reassignment~\cite{pentapati2020pin,pentapati2023pin}.

F2F stacking adds a tier dimension to this problem: unlike in a 2D design, timing depends on tier assignment as well as planar location, since a connection either stays within a tier or crosses tiers through a hybrid bond~\cite{pentapati2023pin,zhao2025toward}. Post-route restructuring therefore presents three challenges. First, locating the bottleneck of a critical cone requires its tiers and inter-tier connections in addition to arrival times, shared loads, and placement. Second, a replacement must preserve the cone interface and assign every new cell to a tier. Third, its gain is known only after rerouting and fresh extraction, because routing outcomes shift under small perturbations~\cite{kahng2002measurement} and the rewrite changes which of its connections cross tiers.

\begin{figure}[t]
\centering
\includegraphics[width=\columnwidth]{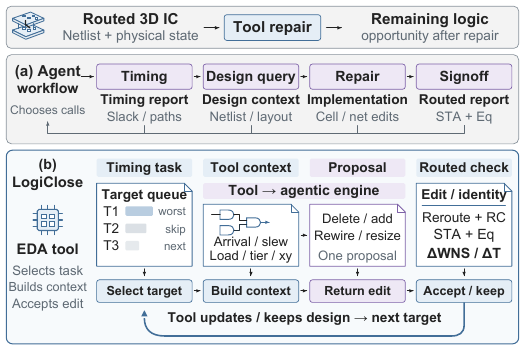}
\caption{Call direction in post-route timing closure. (a) An agent-driven workflow invokes EDA tools. (b) In \system{}, the timing-closure tool builds the context, invokes an agentic engine, and verifies its proposal.}
\label{fig:motivation}
\end{figure}

The space of functionally equivalent local structures is large and depends on the timing profile of each cone, which suits LLM-based agents that optimize through tool interaction and feedback~\cite{wu2024chateda,ghose2025orfs,agenticpd}. As illustrated in \Cref{fig:motivation}(a), in such an agent-driven workflow, the agent queries the design, invokes EDA tools, and acts on their outputs. These agents, however, drive 2D flows by scripts and parameters~\cite{wu2024chateda,wu2025openroad}, whose reports expose neither the tier-aware state of a routed cone nor a reference for the rerouting shift. Of the three challenges, only the second is a search for an agent: the context of the first resides in the flow's routed two-tier database, and the third is a signoff decision, which industrial platforms also keep with native engines~\cite{cadence2026toolagents,synagentarch}.

We therefore present \system{}, a tool-integrated agentic framework for post-route local logic restructuring in F2F 3D ICs. As illustrated in \Cref{fig:motivation}(b), the timing-closure tool selects critical regions, constructs their timing context, and evaluates candidate rewrites, while an LLM-based agentic engine explores functionally equivalent alternatives.

Overall, our contributions are summarized as follows:
\begin{itemize}
\item We introduce a tool-integrated agentic framework for post-route logic restructuring in F2F 3D ICs, separating agent-based candidate exploration from tool-controlled optimization and signoff.
\item We develop an arrival-profile context that captures input arrivals, shared loads, placement, and tier information to guide local logic restructuring toward routed timing bottlenecks.
\item We establish a routed timing-closure flow that combines agent-assigned placement with tool-driven legalization, rerouting, and signoff timing. Candidate acceptance is based on matched identity replay and functional equivalence checking.
\item On eight routed 3D cases, \system{} improves WNS over post-route repair on every case, by up to 45\,ps (up to 5.0\,\% in maximum frequency), while OpenROAD restructuring degrades timing.
\end{itemize}
\section{Preliminaries and Problem Formulation}

\subsection{Post-Route Timing Closure and Logic Restructuring}
In F2F 3D ICs~\cite{pentapati2023pin,ku2019compact}, cells occupy two tiers connected through hybrid-bond terminals (\hbt{}s), so path delays depend on cell locations, intra-tier wiring, and inter-tier connections. Our implementation uses a merged database of both tiers and their interconnect~\cite{taiwei}, and timing is evaluated from the parasitics extracted after routing. Post-route timing closure applies engineering change orders (ECOs), followed by physical updates and timing evaluation~\cite{chuang2014signoff}. Conventional repair relies on gate sizing and buffer insertion~\cite{openroadresizerdocs,cadenceinnovusds}. In contrast, local logic restructuring instead replaces a combinational region with an equivalent implementation that reorganizes the computation along a critical path~\cite{jiang1997post,brenner2022delay}. However, an equivalent replacement may introduce different loads and wire delays after implementation.
Existing restructuring approaches have important limitations in this setting. Classical rewiring and arrival-driven restructuring use predefined transformation strategies and placement-stage delay models~\cite{chang1997postlayout,chang2007safe,werber2007timing}. Placement-aware resynthesis incorporates physical information~\cite{pu2024lesyn,jiang2026timing,fang2026layout} into logic selection, but does not account for the effects of detailed rerouting and inter-tier connections in its acceptance decision. OpenROAD's restructuring commands~\cite{openroadrmp} search ABC scripts using estimated parasitics and do not enforce equivalence checking. Commercial critical-region restructuring~\cite{cadence2019crr} is not accessible through an open 3D database. Existing 3D post-route flows close timing through sizing, buffering, and tier reassignment~\cite{pentapati2020pin,pentapati2023pin}. Meanwhile, LLM-based closure agents focus on flow parameter optimization~\cite{ghose2025orfs,agenticpd} or FPGA checkpoint modification~\cite{lin2026pact}. None of them restructures the logic of a routed 3D critical cone with matched physical evaluation, signoff timing, and functional equivalence checking.

\subsection{Tool-Integrated Restructuring}

\begin{figure}[t]
\centering
\includegraphics[width=\columnwidth]{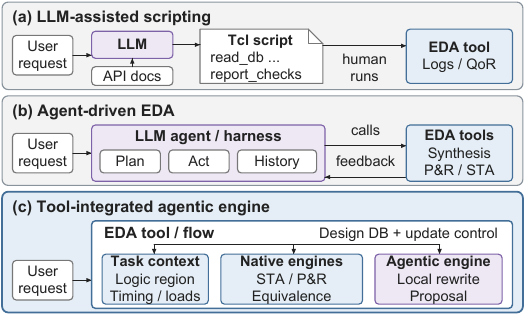}
\caption{Three AI/EDA integration boundaries. (a) An LLM assists script generation; humans run it. (b) An agent plans, calls tools, and reads feedback. (c) The EDA flow owns the design and invokes native and agentic engines.}
\label{fig:integration}
\end{figure}

AI-assisted EDA systems can be organized by how the agent interacts with the design and implementation tools. As illustrated in \Cref{fig:integration}, three representative integration models are LLM-assisted scripting, agent-driven EDA, and tool-integrated agentic engines. In LLM-assisted scripting, an LLM generates scripts that are executed and evaluated by the user. In agent-driven EDA, an agent directly plans and invokes EDA tools, using their feedback to guide subsequent actions. With a tool-integrated agentic engine, the EDA flow retains ownership of the design and invokes the engine for a bounded optimization task.
Industrial EDA platforms increasingly adopt the third model, in which native engines remain responsible for implementation and verification, while the platform provides structured design context to AI agents. For example, Cadence integrates Innovus with Tempus signoff timing~\cite{cadence2026toolagents,cadence2026innostack}, Synopsys uses native EDA engines for execution and validation~\cite{synagentarch}, and Siemens connects AI-assisted workflows with Aprisa and Calibre~\cite{siemensfuse}. These systems also provide structured context through shared design representations~\cite{cadence2026chipstacksuperagent}, retrieval pipelines~\cite{synagentarch,syncopilot}, and integrated design data~\cite{siemensfuse}.

LogiClose follows this tool-integrated model for post-route logic restructuring in 3D ICs. The timing-closure flow selects the optimization target and constructs its physical and timing context before invoking the agentic engine. The engine explores equivalent local structures and returns a candidate, while the flow independently performs physical evaluation and determines whether to update the design. This separation keeps candidate exploration flexible while preserving deterministic control over implementation and signoff.

\subsection{Problem Formulation}
Our objective is to improve the timing of a routed 3D IC through local logic restructuring. Given an initial routed design $X_0$, let $X$ denote a candidate design, including its netlist and physical implementation. We seek a functionally equivalent design that maximizes post-route worst setup slack:
\begin{equation}
  \max_X\quad \mathrm{WNS}_{\mathrm{route}}(X).
  \label{eq:objective}
\end{equation}
Here $\mathrm{WNS}_{\mathrm{route}}$ is the worst register-to-register setup slack after routing. Restructuring is restricted to bounded combinational regions; registers, timing constraints, and the placement and tier assignments of untouched cells remain fixed. Because shared nets and loads can propagate timing effects beyond the selected path, each candidate is evaluated after rerouting.
\section{Methodology}

\begin{figure}[t]
\centering
\begingroup
\definecolor{flowink}{HTML}{222222}
\definecolor{flowborder}{HTML}{89939C}
\definecolor{flowgray}{HTML}{F3F3F3}
\definecolor{flowllm}{HTML}{EEE8F5}\definecolor{flowllme}{HTML}{7E62A8}
\definecolor{flowtool}{HTML}{E5EEF6}\definecolor{flowtoole}{HTML}{426E98}
\begin{tikzpicture}[x=1mm,y=1mm,text=flowink,
  font=\fontsize{7}{8}\selectfont,
  box/.style={draw=flowborder,line width=.4pt,rounded corners=.4mm,align=center,inner sep=.4mm},
  arrow/.style={-{Latex[length=1.1mm,width=.85mm]},draw=flowink,line width=.45pt},
  title/.style={font=\fontsize{7}{8}\selectfont\bfseries,align=center,inner sep=0pt},
  cell/.style={draw=flowborder,line width=.35pt,rounded corners=.3mm,align=center,fill=white,minimum width=22.2mm,minimum height=6.8mm,text width=21.8mm,inner sep=.2mm},
  side/.style={font=\fontsize{7}{8}\selectfont\bfseries,rotate=90,inner sep=0pt},
  band/.style={line width=.5pt,rounded corners=.6mm},
  data/.style={font=\fontsize{6.5}{7}\selectfont,anchor=west,inner sep=0pt}]
\def\xa{20}\def\xb{44.5}\def\xc{69}
\def\fa{flowtool}\def\ea{flowtoole}\def\fb{flowtool}\def\eb{flowtoole}\def\fc{flowtool}\def\ec{flowtoole}
\newcommand{\flowband}[9]{\draw[band,draw=#2,fill=#1] (0,#3) rectangle (82,#3+13);
  \node[side] at (4.1,#3+6.5) {#4};
  \node[title] at (44.5,#3+10.6) {#5};
  \node[cell,fill=\fa,draw=\ea] (#9a) at (\xa,#3+5.1) {#6};
  \node[cell,fill=\fb,draw=\eb] (#9b) at (\xb,#3+5.1) {#7};
  \node[cell,fill=\fc,draw=\ec] (#9c) at (\xc,#3+5.1) {#8};
  \draw[arrow] (#9a.east) -- (#9b.west);
  \draw[arrow] (#9b.east) -- (#9c.west);
}
\node[box,fill=white,minimum width=82mm,minimum height=4.8mm,font=\fontsize{7}{8}\selectfont\bfseries] (input) at (41,71.1) {Input: routed 3D design after repair};
\flowband{flowgray}{flowborder}{54.4}{Context}{A. Timing-conditioned local task (\Cref{subsec:kit})}{Pick the worst\\endpoint group}{Extract logic cone,\\keep its boundary}{Arrival times, loads,\\tiers, and headroom}{A}
\def\fa{flowllm}\def\ea{flowllme}\def\fc{flowllm}\def\ec{flowllme}
\flowband{flowgray}{flowborder}{38.4}{Engine}{B. Feedback-guided proposal (\Cref{subsec:restructuring})}{Rewrite the cone\\on a design copy}{Tool checks: wiring,\\equivalence, timing}{Revise on feedback,\\submit one edit}{B}
\def\fa{flowtool}\def\ea{flowtoole}\def\fc{flowtool}\def\ec{flowtoole}
\flowband{flowgray}{flowborder}{22.4}{Replay}{C. Matched physical evaluation (\Cref{subsec:evaluator})}{Put the same cells\\back as a control}{Reroute, extract, and\\sign off both designs}{Gain over control:\\target and design}{C}
\flowband{flowgray}{flowborder}{6.4}{Update}{D. Acceptance and closure (\Cref{subsec:loop})}{Accept if equivalent\\and timing improves}{Commit the edit\\or keep the design}{Update timing and\\pick the next target}{D}
\draw[arrow] (Bc.south) |- (\xb,38.4) -| (Ba.south);
\draw[arrow] (\xb,68.7) -- (\xb,67.4);
\draw[arrow] (\xb,54.4) -- (\xb,51.4); \node[data] at (\xb+1.2,52.9) {task and context};
\draw[arrow] (\xb,38.4) -- (\xb,35.4); \node[data] at (\xb+1.2,36.9) {one edit};
\draw[arrow] (\xb,22.4) -- (\xb,19.4); \node[data] at (\xb+1.2,20.9) {measured gains};
\node[box,fill=white,minimum width=25.5mm,minimum height=5.2mm,inner sep=.2mm] (stop) at (12.75,2.5) {Stop: no gain or budget};
\node[box,fill=white,minimum width=25.5mm,minimum height=5.2mm,inner sep=.2mm] (fall) at (41,2.5) {Fallback, target gain};
\node[box,fill=flowtool,draw=flowtoole,minimum width=25.5mm,minimum height=5.2mm,inner sep=.2mm,font=\fontsize{7}{8}\selectfont\bfseries] (out) at (69.25,2.5) {Final accepted design};
\draw[arrow] (stop.east) -- (fall.west);
\draw[arrow] (fall.east) -- (out.west);
\draw[arrow] (12.75,6.4) -- (stop.north);
\draw[arrow] (82,12.9) -- (84.6,12.9) -- (84.6,60.9) -- (82.2,60.9);
\node[font=\fontsize{6.5}{7}\selectfont,rotate=90,fill=white,inner sep=.4pt] at (84.6,36.9) {next call};
\end{tikzpicture}
\endgroup
\space
\caption{\system{} workflow: a timing-conditioned task, an engine proposal on a copy, matched physical evaluation, and an acceptance test that closes the loop. The purple steps are the agentic engine; the tool runs every other step.}
\label{fig:framework}
\end{figure}
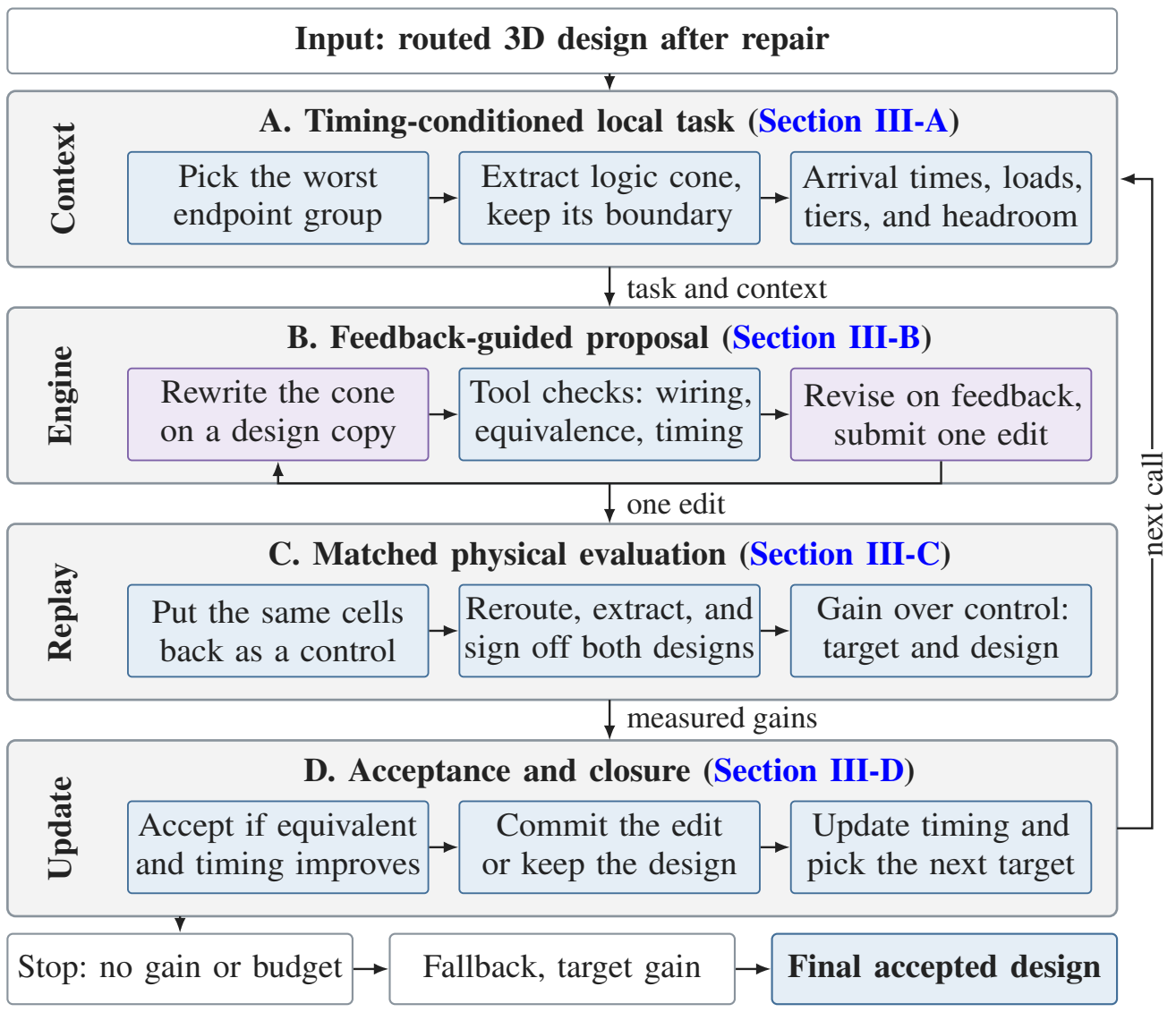

Problem~\Cref{eq:objective} is a local search over a costly, noisy objective. One value of the objective costs a reroute, an extraction, and a signoff run. Rerouting moves that value even when the logic is unchanged. And the design slack is a minimum over endpoints, so a rewrite pays off only where that minimum is attained. \system{} meets these with three mechanisms: a headroom bound decides where an evaluation is worth its cost (\Cref{subsec:kit}), a hybrid-parasitic screen refines a candidate before any reroute (\Cref{subsec:restructuring}), and an identity control removes the rerouting shift from the measured gain (\Cref{subsec:evaluator}). \Cref{fig:framework} links the stages, and \Cref{alg:loop} gives the loop that the acceptance test of \Cref{subsec:loop} closes.

\subsection{Timing-Conditioned Local Task}
\label{subsec:kit}
At call $k$, the flow ranks the register endpoints of the accepted design $X_k$ by signoff slack and selects the target $T_k$: the worst endpoint that is still open, with the endpoints that share its critical logic. The engine rewrites a combinational region $C$ in the fan-in of $T_k$. The observation $O_k=O(X_k,T_k)$ is the arrival profile of that fan-in. It lists the worst register-to-register paths pin by pin, each pin with its arrival, slack, load capacitance, and fanout. It comes with the routed database, which gives every cell a location and a tier, and with the verdicts of earlier calls.

Arrivals decide which structure is fastest. Consider a function of $n$ inputs with arrivals $a_1,\dots,a_n$, built from gates with at most $q$ inputs and a delay of at least $d$. If input $i$ passes $\ell_i$ gates, the output arrives no earlier than $A=\max_i(a_i+d\,\ell_i)$, and the depths of such a circuit satisfy $\sum_i q^{-\ell_i}\le1$. Substituting $\ell_i\le(A-a_i)/d$ gives
\begin{equation}
\begin{aligned}
 A&\ge d\log_q\sum_{i=1}^{n}q^{\,a_i/d}\\
  &=a_{\max}+d\log_q\Bigl(1+\sum_{i\ne\max}q^{-(a_{\max}-a_i)/d}\Bigr).
\end{aligned}
\end{equation}
The first line is the classical bound~\cite{werber2007timing,brenner2022delay}. The second separates the latest input from a correction that shrinks geometrically with the lead of the other inputs. With equal arrivals it is the balanced depth $d\log_q n$; with one late input it nearly vanishes, and the fastest structure precomputes the early inputs and merges the late one near the output. In Case~4 of \Cref{sec:exp}, one input of a carry chain arrives 57\,ps after the latest of the other eleven operands. For two-input gates of up to 20\,ps, the bound lies less than two gate delays after that input, yet in the routed design it ripples through five cells.

The profile also bounds what a region can deliver. Let $s_e$ be the slack of a target endpoint $e$, and $s_e^{\setminus C}$ the slack of its worst path that avoids every cell of $C$. With the untouched paths held fixed, rewriting $C$ gains at most
\begin{equation}
 U(C,e)=s_e^{\setminus C}-s_e
 \label{eq:headroom}
\end{equation}
at $e$, because a sibling path outside $C$ then becomes the worst. The flow evaluates $U$ on the current parasitics, so the engine can drop a region before it designs a rewrite. A call may declare its target exhausted only if every region it examined has $U<\gamma$, the target-gain threshold of \Cref{subsec:loop}; the flow then closes that target, and a claim with a larger bound counts as a rejection.

The edit domain makes the task executable. For replacement $C_a$ produced by edit $a$, admissibility requires
\begin{equation}
 \mathcal{F}_C=\{a:\ f_{C_a}\equiv f_C,\quad \partial C_a=\partial C\},
\end{equation}
where $\partial C$ is the input/output interface. Every boundary output keeps its function for all boundary-input assignments, and registers, constraints, and the placement and tiers of untouched cells stay fixed.

\subsection{Feedback-Guided Proposal Construction}
\label{subsec:restructuring}
The engine turns the timing hypothesis into an explicit edit on a copy of $X_k$. The directive \texttt{DEL} removes a cell in $C$, \texttt{NEW} instantiates a library cell with a location and a tier, and \texttt{CONX} connects a pin to a net. Resizing replaces a cell with another drive strength. Two directives are specific to the stack: \texttt{RETIER} moves a cell to the other tier, and \texttt{SPLIT} applies the flow's inter-tier rule to a net, driving its far-tier sinks through a buffer at their centroid. Each edit is thus realized by local place-and-route. The engine chooses a tier and a location for every new cell and can revise them with the feedback below, just as it revises the logic. The flow moves each new cell to the nearest free site on its tier, keeps every other cell in place, and later reroutes, by default, only the nets that the edit touches; in the runs of \Cref{tab:main} it displaces a new cell by at most 6.2\,\textmu m.

Three optional checks give feedback. A connectivity check exposes missing or multiple drivers and unconnected inputs. Equivalence is checked in two steps. The flow first differences the two netlists with buffers folded into wires, aligns the ports of the changed region, and compares the two cones with ABC~\cite{brayton2010abc}. If that local test fails, the flow compares the full fan-in cones of the region outputs, cut at registers and primary inputs. A timing screen then reports the estimated slack of every affected endpoint within minutes. It uses hybrid parasitics:
\begin{equation}
 \widehat{P}_a(n)=
 \begin{cases}
 P_{\mathrm{route}}(n), & n\text{ untouched},\\
 P_{\mathrm{route}}(n)\oplus B_a(n), & n\text{ kept, pins changed},\\
 P_{\mathrm{place},a}(n), & n\text{ created by }a.
 \end{cases}
 \label{eq:hybrid-rc}
\end{equation}
A net that existed before the edit keeps its extracted network $P_{\mathrm{route}}$: a new pin takes the node of the deleted pin it replaces, or hangs on a short branch $B_a$ from the nearest sink. Only nets created by the edit use a placement-based estimate, so the screen matches signoff timing exactly for an empty edit, and only touched nets carry estimates.

Within a call, the engine alternates between revising the edit and requesting these checks ($\textsc{Invoke}$ in \Cref{alg:loop}). A call returns one edit or none under a fixed time budget, 90\,min in our experiments, and never modifies the design $X_k$.

\subsection{Matched Physical Evaluation}
\label{subsec:evaluator}
Rerouting changes wire delays and coupling even with unchanged logic, so the raw change from $X_k$ mixes the edit with a replay shift. The evaluator therefore builds a matched reference. For submitted edit $a$, the flow creates an identity control $a_{\mathrm{id}}$ that removes and reinstantiates the same cells with unchanged logic. Candidate and identity both start from $X_k$ and release the same nets for rerouting with the same settings. Each undergoes fresh parasitic extraction and signoff timing, and the candidate is checked for equivalence again on the routed netlist. The resulting designs are $X_a$ and $X_{\mathrm{id}}=X_{a_{\mathrm{id}}}$. Invalid edits or failed validation are rejected. Design-rule violations are recorded for every edit and do not gate acceptance.

Let $T$ be the register endpoints in the fanout of the region outputs, which include the target, $S_T(X)=\min_{e\in T}s_e(X)$ their worst slack, and $W(X)$ the design \wns{}. The evaluator reports two control-relative gains,
\begin{equation}
 \Delta_T=S_T(X_a)-S_T(X_{\mathrm{id}}),\quad
 \Delta_W=W(X_a)-W(X_{\mathrm{id}}).
\label{eq:excess}
\end{equation}
They differ from the raw change by the shift of the identity replay:
\begin{equation}
 W(X_a)-W(X_k)=
 \underbrace{W(X_{\mathrm{id}})-W(X_k)}_{\text{identity replay shift}}
 +\Delta_W(a).
\end{equation}
If the replay adds a common shift $\varepsilon$ to both designs, which releasing the same nets under the same settings is meant to ensure, $\varepsilon$ cancels in~\Cref{eq:excess} and enters the raw change in full. The shift is not negligible. Over the 189 identity replays behind \Cref{tab:main}, its median magnitude is 2.0\,ps, but it exceeds 10\,ps in 24 calls and reaches 151\,ps.

\subsection{Acceptance and Closure}
\label{subsec:loop}
The objective is a minimum, $W(X)=\min\{S_T(X),S_{\bar T}(X)\}$ with $\bar T$ the remaining endpoints, so improving $T$ can expose a limiting endpoint in $\bar T$ and leave $W$ unchanged, while a change to shared loads can harm other paths. The flow therefore accepts when
\begin{equation}
\begin{aligned}
 \mathcal{A}(a)={}&\mathrm{Eq}(a)\land\bigl[\Delta_W\ge\beta\\
 &{}\lor (|\Delta_W|<\beta\land\Delta_T\ge\gamma)\bigr],
\end{aligned}
\label{eq:accept}
\end{equation}
where $\mathrm{Eq}(a)$ denotes passing routed-netlist equivalence. The first branch accepts a design gain of at least $\beta$, a band set above the typical replay shift. The second accepts target progress of at least $\gamma$ while the design stays inside that band, which lets the loop work through a competing bottleneck.

Two properties follow from~\Cref{eq:accept}. First, every accepted $X_{k+1}$ is equivalent to $X_k$ after routing, so by induction the returned design is equivalent to $X_0$. Second, every accepted edit has $\Delta_W>-\beta$, so $m$ accepted edits lose less than $m\beta$ to their controls in total, and an edit accepted by the first branch loses nothing.

\begin{algorithm}[t]
\caption{\system{} closure loop}
\label{alg:loop}
\small
\DontPrintSemicolon
\SetCommentSty{textnormal}
\SetKwInput{KwOut}{Output}
\KwIn{Routed design $X_0$; engine $\pi$; thresholds $\beta,\gamma$;\\ window $w$; fallback limit $\ell$}
\KwOut{Final accepted design}
$k\gets0$; $r\gets0$; $\rho(\cdot)\gets0$\;
\While{budget remains and $r<w$}{
  $T_k\gets\textsc{SelectTarget}(X_k,\rho)$\nllabel{ln:select}\;
  $O_k\gets\textsc{BuildContext}(X_k,T_k)$ \tcp*{\Cref{eq:headroom}}
  $a\gets\textsc{Invoke}(\pi,T_k,O_k)$ \tcp*{region $C$ and edit}
  $e_a\gets\mathrm{false}$\;
  \If{$a\ne\varnothing$ and $a\in\mathcal F_C$}{
    $a_{\mathrm{id}}\gets\textsc{Identity}(X_k,a)$\;
    \ForEach{$z\in\{a,a_{\mathrm{id}}\}$}{
      $X_z\gets\textsc{Reroute}(X_k,z)$\;
      $\textsc{Extract}(X_z)$; $\textsc{SignoffSTA}(X_z)$\;
    }
    $e_a\gets\textsc{RoutedEq}(X_a,X_k)$\;
    \lIf{$e_a$}{$(\Delta_T,\Delta_W)\gets$ gains \Cref{eq:excess}}
  }
  \eIf{$e_a$ and $\mathcal A(a)$ from~\Cref{eq:accept}}{
    $X_{k+1}\gets X_a$; $r\gets0$; $\rho(T_k)\gets0$\;
  }{
    $X_{k+1}\gets X_k$; $r\gets r+1$; $\rho(T_k)\gets\rho(T_k)+1$\;
  }
  $k\gets k+1$\nllabel{ln:inc}\;
}
While budget remains, repeat lines~\ref{ln:select}--\ref{ln:inc} at most $\ell$ times, accepting iff $e_a$, $\Delta_T\ge\gamma$, and $\Delta_W>-\beta$\;
\KwRet{$X_k$}\;
\SetKwProg{Fn}{Procedure}{:}{}
\Fn{$\textsc{Invoke}(\pi,T_k,O_k)$}{
  $h_0\gets(T_k,O_k)$; $t\gets0$; $a\gets\varnothing$\;
  \While{call time remains and $\pi$ has not stopped}{
    $u_t\gets\pi(h_t)$\;
    \lIf{$u_t$ submits an edit $a'$}{$a\gets a'$; $o_{t+1}\gets\varnothing$}
    \lElse{$o_{t+1}\gets$ Conn, Eq, or screen~\Cref{eq:hybrid-rc} on $u_t$}
    $h_{t+1}\gets h_t\oplus(u_t,o_{t+1})$; $t\gets t+1$\;
  }
  \KwRet{$a$} \tcp*{one edit or none; $X_k$ untouched}
}
\end{algorithm}

In \Cref{alg:loop}, each call rebuilds the context, because an accepted rewrite can move the worst path. $\textsc{SelectTarget}$ returns the worst target whose rejection count $\rho$ is below two. The counter $r$ ends the main phase after $w$ consecutive failures; three consecutive targets closed by the headroom bound also end it. A short fallback phase then spends at most $\ell$ calls on the stalled bottleneck under~\Cref{eq:accept} restricted to edits that advance their target: $\Delta_T\ge\gamma$ with $\Delta_W>-\beta$. Since acceptance is relative to the identity replay, accepted-state \wns{} can decrease. $\textsc{Invoke}$ keeps the latest submitted edit, so a call that reaches its time limit still returns its most recent proposal. The task/proposal interface allows replacing the model or agent harness while retaining the same physical evaluation and update rule.
\section{Experiments}
\label{sec:exp}

\begin{table}[!t]
\caption{Cases, clock periods, and size of the original routed designs.}
\label{tab:cases}
\centering
\experimenttablefont
\setlength{\tabcolsep}{1.5pt}
\begin{tabular*}{\columnwidth}{@{\extracolsep{\fill}}lll r rrrrr@{}}
\toprule
Case & Design & Node & $T_{\mathrm{clk}}$ (ns) & Cells (k) & Nets (k) & \hbt{}s & WL (mm) & Power (mW) \\
\midrule
Case 1 & picorv32 & NG45 & $0.70$ & $21.9$ & $24.4$ & $987$ & $318.1$ & $76.4$ \\
Case 2 & picorv32 & ASAP7 & $0.70$ & $19.1$ & $19.5$ & $592$ & $86.0$ & $17.6$ \\
Case 3 & jpeg & NG45 & $1.00$ & $65.2$ & $77.0$ & $1521$ & $595.1$ & $483.0$ \\
Case 4 & jpeg & ASAP7 & $0.62$ & $59.9$ & $67.6$ & $1350$ & $162.4$ & $135.0$ \\
Case 5 & oc\_sha3 & NG45 & $1.50$ & $60.8$ & $62.8$ & $3819$ & $1077.3$ & $744.0$ \\
Case 6 & oc\_sha3 & ASAP7 & $0.60$ & $72.8$ & $72.7$ & $4100$ & $488.3$ & $921.0$ \\
Case 7 & dynamic\_node & NG45 & $1.08$ & $14.0$ & $16.5$ & $522$ & $223.4$ & $38.4$ \\
Case 8 & dynamic\_node & ASAP7 & $0.70$ & $14.9$ & $15.3$ & $335$ & $66.2$ & $14.9$ \\
\bottomrule
\end{tabular*}
\end{table}
\begin{table*}[t]
\centering
\caption{Post-route signoff PPA on the eight cases of \Cref{tab:cases}. WNS (ps), TNS (ns), $f_{\max}=1/(T_{\mathrm{clk}}-\mathrm{WNS})$ (GHz), area ($10^3\,\mu$m$^2$), power (mW), routed wirelength (mm), and HBT count; \system{} is the mean of three seeds; bold marks the best of Repair, Rule-based, and \system{} per column.}
\label{tab:main}
\experimenttablefont
\setlength{\tabcolsep}{2.5pt}
\fontsize{6.5}{7.2}\selectfont
\begin{tabular*}{\textwidth}{@{\extracolsep{\fill}}c l rrrrrrr | c l rrrrrrr@{}}
\toprule
Case & Method & WNS$\uparrow$ & TNS$\uparrow$ & $f_{\max}\uparrow$ & Area$\downarrow$ & Power$\downarrow$ & WL$\downarrow$ & HBT$\downarrow$ & Case & Method & WNS$\uparrow$ & TNS$\uparrow$ & $f_{\max}\uparrow$ & Area$\downarrow$ & Power$\downarrow$ & WL$\downarrow$ & HBT$\downarrow$ \\
\midrule
\multirow{4}{*}{1} & Original & $-304.5$ & $-120.9$ & $0.996$ & $31.41$ & $76.4$ & $318.1$ & $987$ & \multirow{4}{*}{2} & Original & $-121.7$ & $-6.9$ & $1.217$ & $2.29$ & $17.6$ & $86.0$ & $592$ \\
 & Repair & $-208.7$ & $-87.0$ & $1.100$ & $\mathbf{32.70}$ & $\mathbf{79.8}$ & $\mathbf{321.2}$ & $\mathbf{987}$ &  & Repair & $23.3$ & $\mathbf{0.0}$ & $1.478$ & $\mathbf{2.29}$ & $\mathbf{17.4}$ & $\mathbf{86.1}$ & $\mathbf{592}$ \\
 & Rule-based & $-201.8$ & $\mathbf{-84.2}$ & $1.109$ & $32.71$ & $80.0$ & $321.4$ & $991$ &  & Rule-based & $33.2$ & $\mathbf{0.0}$ & $1.500$ & $\mathbf{2.29}$ & $\mathbf{17.4}$ & $86.2$ & $\mathbf{592}$ \\
 & \textbf{\system{}} & $\mathbf{-193.3}$ & $-85.3$ & $\mathbf{1.119}$ & $32.71$ & $79.9$ & $321.9$ & $990$ &  & \textbf{\system{}} & $\mathbf{45.0}$ & $\mathbf{0.0}$ & $\mathbf{1.527}$ & $\mathbf{2.29}$ & $17.5$ & $86.6$ & $593$ \\
\midrule
\multirow{4}{*}{3} & Original & $-1849.3$ & $-2167.3$ & $0.351$ & $94.51$ & $483.0$ & $595.1$ & $1521$ & \multirow{4}{*}{4} & Original & $-950.1$ & $-371.2$ & $0.637$ & $6.71$ & $135.0$ & $162.4$ & $1350$ \\
 & Repair & $-557.1$ & $-291.4$ & $0.642$ & $\mathbf{95.78}$ & $\mathbf{421.0}$ & $\mathbf{602.7}$ & $\mathbf{1521}$ &  & Repair & $-272.5$ & $-114.6$ & $1.120$ & $\mathbf{6.78}$ & $\mathbf{130.0}$ & $\mathbf{165.4}$ & $\mathbf{1350}$ \\
 & Rule-based & $-557.1$ & $-292.3$ & $0.642$ & $95.79$ & $\mathbf{421.0}$ & $602.8$ & $\mathbf{1521}$ &  & Rule-based & $-275.3$ & $-115.5$ & $1.117$ & $6.79$ & $\mathbf{130.0}$ & $165.6$ & $\mathbf{1350}$ \\
 & \textbf{\system{}} & $\mathbf{-523.5}$ & $\mathbf{-281.4}$ & $\mathbf{0.656}$ & $95.94$ & $429.3$ & $606.7$ & $\mathbf{1521}$ &  & \textbf{\system{}} & $\mathbf{-230.3}$ & $\mathbf{-111.7}$ & $\mathbf{1.176}$ & $6.82$ & $131.0$ & $167.0$ & $\mathbf{1350}$ \\
\midrule
\multirow{4}{*}{5} & Original & $-578.3$ & $-630.7$ & $0.481$ & $65.46$ & $744.0$ & $1077.3$ & $3819$ & \multirow{4}{*}{6} & Original & $-620.3$ & $-521.1$ & $0.819$ & $8.15$ & $921.0$ & $488.3$ & $4100$ \\
 & Repair & $-427.4$ & $-438.6$ & $0.519$ & $\mathbf{68.52}$ & $\mathbf{805.0}$ & $\mathbf{1086.2}$ & $\mathbf{3819}$ &  & Repair & $-350.5$ & $-454.2$ & $1.052$ & $\mathbf{8.26}$ & $940.0$ & $\mathbf{490.3}$ & $\mathbf{4100}$ \\
 & Rule-based & $-427.0$ & $\mathbf{-426.9}$ & $0.519$ & $68.53$ & $\mathbf{805.0}$ & $\mathbf{1086.2}$ & $\mathbf{3819}$ &  & Rule-based & $-345.8$ & $-449.5$ & $1.057$ & $\mathbf{8.26}$ & $\mathbf{939.0}$ & $490.8$ & $4103$ \\
 & \textbf{\system{}} & $\mathbf{-382.9}$ & $-433.0$ & $\mathbf{0.531}$ & $68.54$ & $806.3$ & $1086.7$ & $\mathbf{3819}$ &  & \textbf{\system{}} & $\mathbf{-332.1}$ & $\mathbf{-448.2}$ & $\mathbf{1.073}$ & $\mathbf{8.26}$ & $942.0$ & $491.6$ & $4102$ \\
\midrule
\multirow{4}{*}{7} & Original & $-260.3$ & $-8.4$ & $0.746$ & $23.47$ & $38.4$ & $223.4$ & $522$ & \multirow{4}{*}{8} & Original & $-217.1$ & $-5.2$ & $1.090$ & $1.87$ & $14.9$ & $66.2$ & $335$ \\
 & Repair & $-125.9$ & $-3.8$ & $0.829$ & $\mathbf{23.52}$ & $\mathbf{38.5}$ & $\mathbf{223.3}$ & $\mathbf{522}$ &  & Repair & $-170.5$ & $-4.2$ & $1.149$ & $\mathbf{1.87}$ & $\mathbf{14.9}$ & $\mathbf{66.4}$ & $\mathbf{335}$ \\
 & Rule-based & $-147.1$ & $-3.8$ & $0.815$ & $23.53$ & $\mathbf{38.5}$ & $223.5$ & $530$ &  & Rule-based & $\mathbf{-128.0}$ & $-3.0$ & $\mathbf{1.208}$ & $\mathbf{1.87}$ & $\mathbf{14.9}$ & $\mathbf{66.4}$ & $\mathbf{335}$ \\
 & \textbf{\system{}} & $\mathbf{-111.0}$ & $\mathbf{-3.2}$ & $\mathbf{0.840}$ & $23.53$ & $\mathbf{38.5}$ & $223.8$ & $\mathbf{522}$ &  & \textbf{\system{}} & $-129.0$ & $\mathbf{-2.8}$ & $1.206$ & $\mathbf{1.87}$ & $15.0$ & $67.1$ & $\mathbf{335}$ \\
\bottomrule
\end{tabular*}
\end{table*}
\begin{figure*}[!t]
\centering
\begin{minipage}[t]{.49\textwidth}\centering
\includegraphics[width=\linewidth]{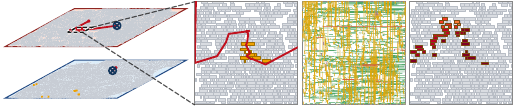}\par\footnotesize (a) Repair
\end{minipage}\hfill
\begin{minipage}[t]{.49\textwidth}\centering
\includegraphics[width=\linewidth]{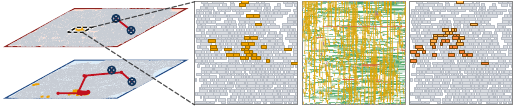}\par\footnotesize (b) \system{}
\end{minipage}
\caption{Case 4 (jpeg/ASAP7, seed 1) after routing: the top-tier carry chain on Repair's worst path is restructured, and the worst path moves elsewhere.}
\label{fig:layout}
\end{figure*}
\begin{table*}[t]
\begingroup
\renewenvironment{table}[1][]{}{}\begin{minipage}[t]{\columnwidth}\begin{table}[t]
\caption{WNS (ps) and TNS (ns) of OpenROAD restructuring on Repair.}
\label{tab:rmp}
\centering
\experimenttablefont
\begin{tabular*}{\columnwidth}{@{\extracolsep{\fill}}l rr rr rr rr@{}}
\toprule
 & \multicolumn{2}{c}{\textbf{Repair}} & \multicolumn{2}{c}{\textbf{OpenROAD}} & \multicolumn{2}{c}{\textbf{OpenROAD (relaxed)}} & \multicolumn{2}{c}{\textbf{\system{}}} \\
\cmidrule(lr){2-3}\cmidrule(lr){4-5}\cmidrule(lr){6-7}\cmidrule(lr){8-9}
Case & WNS & TNS & WNS & TNS & WNS & TNS & WNS & TNS \\
\midrule
Case 1 & $-208.7$ & $-87.0$ & $-2144.8$ & $-818.5$ & \multicolumn{2}{c}{n/a} & $\mathbf{-193.3}$ & $\mathbf{-85.3}$ \\
Case 2 & $23.3$ & $\mathbf{0.0}$ & $23.3$ & $\mathbf{0.0}$ & $-98.4$ & $-0.3$ & $\mathbf{45.0}$ & $\mathbf{0.0}$ \\
Case 3 & $-557.1$ & $-291.4$ & $-3170.5$ & $-2519.2$ & \multicolumn{2}{c}{n/a} & $\mathbf{-523.5}$ & $\mathbf{-281.4}$ \\
Case 4 & $-272.5$ & $-114.6$ & $-544.4$ & $-236.5$ & \multicolumn{2}{c}{n/a} & $\mathbf{-230.3}$ & $\mathbf{-111.7}$ \\
Case 5 & $-427.4$ & $-438.6$ & $-427.4$ & $-438.6$ & \multicolumn{2}{c}{routing fail} & $\mathbf{-382.9}$ & $\mathbf{-433.0}$ \\
Case 6 & $-350.5$ & $-454.2$ & \multicolumn{2}{c}{routing fail} & \multicolumn{2}{c}{n/a} & $\mathbf{-332.1}$ & $\mathbf{-448.2}$ \\
Case 7 & $-125.9$ & $-3.8$ & $-125.9$ & $-3.8$ & $-1378.9$ & $-72.6$ & $\mathbf{-111.0}$ & $\mathbf{-3.2}$ \\
Case 8 & $-170.5$ & $-4.2$ & $-170.5$ & $-4.2$ & $-185.9$ & $-8.7$ & $\mathbf{-129.0}$ & $\mathbf{-2.8}$ \\
\bottomrule
\end{tabular*}
\end{table}\end{minipage}\hfill
\begin{minipage}[t]{\columnwidth}\begin{table}[t]
\caption{Signoff WNS (ps) and TNS (ns) when repair is applied twice.}
\label{tab:repair-twice}
\centering
\experimenttablefont
\begin{tabular*}{\columnwidth}{@{\extracolsep{\fill}}l rr rrr rr rr@{}}
\toprule
 & \multicolumn{2}{c}{\textbf{Repair}} & \multicolumn{3}{c}{\textbf{Repair + Repair}} & \multicolumn{2}{c}{\textbf{\system{}}} & \multicolumn{2}{c}{\textbf{\system{} + Repair}} \\
\cmidrule(lr){2-3}\cmidrule(lr){4-6}\cmidrule(lr){7-8}\cmidrule(lr){9-10}
Case & WNS & TNS & WNS & TNS & Control & WNS & TNS & WNS & TNS \\
\midrule
Case 1 & $-208.7$ & $-87.0$ & $-213.7$ & $\mathbf{-74.8}$ & $-208.7$ & $\mathbf{-193.3}$ & $-85.3$ & \multicolumn{2}{c}{n/a} \\
Case 2 & $23.3$ & $\mathbf{0.0}$ & $22.4$ & $\mathbf{0.0}$ & $23.3$ & $\mathbf{45.0}$ & $\mathbf{0.0}$ & \multicolumn{2}{c}{n/a} \\
Case 3 & $-557.1$ & $-291.4$ & $\mathbf{-498.6}$ & $\mathbf{-251.7}$ & $-557.1$ & $-523.5$ & $-281.4$ & $-508.3$ & $-254.9$ \\
Case 4 & $-272.5$ & $-114.6$ & $-270.6$ & $-114.2$ & $-246.6$ & $\mathbf{-230.3}$ & $\mathbf{-111.7}$ & \multicolumn{2}{c}{n/a} \\
Case 5 & $-427.4$ & $-438.6$ & $-356.7$ & $-379.2$ & $-427.4$ & $-382.9$ & $-433.0$ & $\mathbf{-349.5}$ & $\mathbf{-366.7}$ \\
Case 6 & $-350.5$ & $-454.2$ & $-321.2$ & $-417.2$ & $-350.5$ & $-332.1$ & $-448.2$ & $\mathbf{-316.0}$ & $\mathbf{-416.5}$ \\
Case 7 & $-125.9$ & $-3.8$ & $-170.5$ & $-3.9$ & $-330.2$ & $\mathbf{-111.0}$ & $\mathbf{-3.2}$ & \multicolumn{2}{c}{n/a} \\
Case 8 & $-170.5$ & $-4.2$ & $-168.5$ & $-4.1$ & $-170.7$ & $\mathbf{-129.0}$ & $\mathbf{-2.8}$ & \multicolumn{2}{c}{n/a} \\
\bottomrule
\end{tabular*}
\end{table}\end{minipage}
\endgroup
\end{table*}

\subsection{Experimental Setup}
\label{subsec:exp-setup}
Experiments use Ubuntu 22.04 LTS, dual Intel Xeon Gold 6426Y CPUs, and 256\,GB RAM. All methods use the pinned \engine{} 3D flow~\cite{taiwei}, a Pin-3D-style~\cite{pentapati2023pin} face-to-face implementation on OpenROAD~\cite{ajayi2019toward}, with ABC~\cite{brayton2010abc} for equivalence checking. Engine calls use Harbor~\cite{harbor} containers.\footnote{Artifact available at \url{https://anonymous.4open.science/r/LogiClose-artifact/}, with container definitions in \mbox{docker/}, Harbor tasks in \mbox{harbor/}, case and loop settings in \mbox{configs/}, and instructions in \mbox{docs/REPRODUCING.md}.}
Four designs in Nangate45~\cite{nangate45library} and ASAP7~\cite{clark2016asap7} form eight cases frozen after detailed routing (\Cref{tab:cases}), all with negative register-to-register slack.

We compare \system{} against three baselines: (1) \textit{Repair}, which applies \texttt{repair\_timing}, strengthened on Cases 2, 3, 4, and 6 (by at least 40\,ps) with port-net splitting and \texttt{repair\_design}; (2) \textit{Rule-based}, which moves a worst-path cone's latest input to the last gate by Shannon decomposition; and (3) OpenROAD restructuring~\cite{openroadrmp}, evaluated separately in \Cref{tab:rmp}. All three restructuring methods start from the Repair result and share the same signoff replay.
\system{} uses GPT-6.1 (sol) via Codex CLI (high reasoning effort): eight calls per loop, three seeds per case, $\beta=10$\,ps, $\gamma=50$\,ps, $w=5$, and $\ell=3$. \Cref{tab:abl_engine} lists the model and harness configurations for the engine ablation. \Cref{tab:main} averages the three final accepted designs and derives $f_{\max}$ from the mean \wns{}. Cases 1, 2, and 6 are rerouted in full after each edit; the others reroute only the touched nets. The database and tools reside in the engine's container; task scoping is functional, without enforced access control.

\subsection{Overall Timing Results}
\Cref{tab:main} reports signoff PPA on the eight cases. Repair alone recovers 21\,\% to all of the routed design's violation, for example from $-1849$ to $-557$\,ps on Case 3. On top of it, \system{} improves \wns{} on every case, by 15 to 45\,ps, and $f_{\max}$ by 2.8\,\% in geometric mean. TNS also improves over Repair on all seven cases with negative TNS, by up to 33\,\%, while area, power, wirelength, and HBT count change by at most 0.6, 2.0, 1.1, and 0.3\,\%. Rule-based gains over 3\,ps on only four cases; \system{} gains 14 and 12\,ps more on Cases 6 and 2, and the two are within 10\,ps on Cases 1 and 8 (Rule-based leads Case 8 by 1\,ps). On the other four cases, the fixed rule stays within 3\,ps of Repair on Cases 3 to 5 and worsens Case 7 by 21.2\,ps, while \system{} exceeds it by 33.6 to 45.0\,ps, suggesting that these bottlenecks need structures beyond a fixed rule.

The gain is large relative to what Repair leaves. On Cases 4, 7, and 8, \system{} removes 15, 12, and 24\,\% of the \wns{} violation that remains after Repair, and on Case 2, which Repair already closes, it nearly doubles the positive slack from 23.3 to 45.0\,ps. Per case, $f_{\max}$ rises by 1.3 to 5.0\,\% over Repair. \system{} optimizes timing, so its gain is in \wns{}; the area, power, and wirelength it adds are a small, acceptable overhead, and the mean HBT count grows by at most three. Across the 24 loops, 21 end above Repair.

\Cref{tab:rmp} runs OpenROAD's annealing-based resynthesis~\cite{openroadrmp} with default options on each Repair design, places new cells on the majority tier of the cells they replace, reroutes, and signs off with the same replay. On four cases no path falls below its default threshold; a relaxed threshold makes it act on three of them and fails to route the fourth. Wherever it changes the design, it worsens \wns{} by 15 to 2613\,ps or fails global routing. It chooses ABC scripts by the estimated global slack and keeps the best script found even when that is worse than the start: its own estimate already degrades by 24 to 671\,ps in all eight runs that change the design, before any tier assignment. \system{} differs on both counts: the engine targets the arrival profile of one cone, and the flow accepts an edit only for a gain over its identity control after rerouting.

A second repair pass (\Cref{tab:repair-twice}; Control is the \wns{} of its identity control) moves \wns{} by $-5$ to $+2$\,ps on Cases 1, 2, 4, and 8 (24\,ps below its control on Case 4), where \system{} still gains 15 to 42\,ps. On Cases 3, 5, and 6 the second pass gains 29 to 71\,ps, and repair after \system{} reaches the same level within 10\,ps, exceeding the second pass by 7 and 5\,ps on Cases 5 and 6: there, restructuring and the second repair draw on overlapping headroom. Case 7 cannot be read, because its identity control alone drifts by 204\,ps.

\providecommand{\enginestretch}{1.14}
\begin{table}[t]
\caption{Stage ablation on Cases 4 and 5 with seeds 1 and 2: signoff WNS (ps), TNS (ns), accepted calls, and the USD and hours spent per loop.}
\label{tab:abl-stage}
\centering
\experimenttablefont
\begin{tabular*}{\columnwidth}{@{\extracolsep{\fill}}l rrrrr rrrrr@{}}
\toprule
 & \multicolumn{5}{c}{\textbf{Case 4}} & \multicolumn{5}{c}{\textbf{Case 5}} \\
\cmidrule(lr){2-6}\cmidrule(lr){7-11}
Configuration & WNS & TNS & Acc. & USD & Hours & WNS & TNS & Acc. & USD & Hours \\
\midrule
Repair & $-272.5$ & $-114.6$ & n/a & n/a & n/a & $-427.4$ & $-438.6$ & n/a & n/a & n/a \\
\system{} & $\mathbf{-230.0}$ & $\mathbf{-111.0}$ & 11/16 & $31.5$ & $14.7$ & $\mathbf{-382.7}$ & $-435.9$ & 13/16 & $27.7$ & $12.9$ \\
w/o context & $-251.7$ & $-113.9$ & 9/16 & $20.3$ & $13.9$ & $-403.4$ & $\mathbf{-434.9}$ & 11/16 & $26.3$ & $11.9$ \\
w/o tool checks & $-233.1$ & $-112.8$ & 6/16 & $\mathbf{8.1}$ & $\mathbf{9.5}$ & $-385.4$ & $-435.4$ & 11/16 & $\mathbf{5.7}$ & $\mathbf{7.0}$ \\
\bottomrule
\end{tabular*}
\end{table}
\begin{figure*}[t]
\begingroup
\renewenvironment{figure}[1][]{}{}\begin{minipage}[t]{\columnwidth}\begin{figure}[!t]
\centering
\includegraphics[width=\columnwidth]{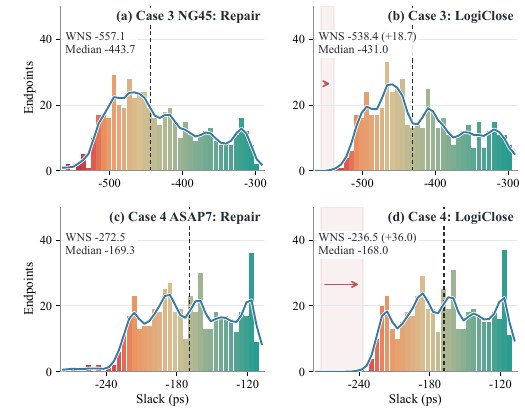}
\caption{Register-to-register slack of each state's worst 500 endpoints on jpeg (Cases 3 and 4, seed 1). Per case, panels share bins, axes, and a color scale fixed to Repair. Dashed: median; blue: smoothed counts; shaded: WNS shift.}
\label{fig:slack-distributions}
\end{figure}\end{minipage}\hfill
\begin{minipage}[t]{\columnwidth}\begin{figure}[!t]
\centering
\includegraphics[width=\columnwidth]{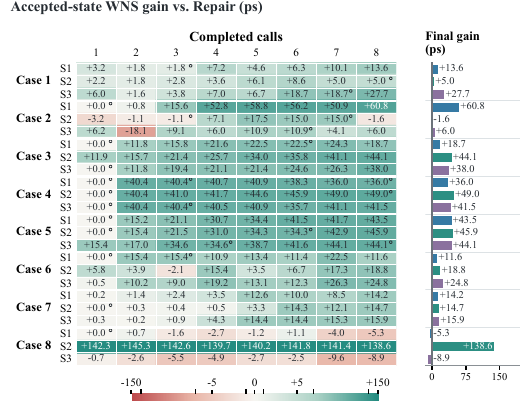}
\caption{Per-call WNS gain over Repair for the three seeds of each case. Cells show accepted states; open dots mark rejected calls. Colors share a nonlinear scale; right-hand bars give each final signoff gain on a linear scale.}
\label{fig:wns-progress}
\end{figure}\end{minipage}
\endgroup
\end{figure*}
\begin{table*}[t]
\begingroup
\renewenvironment{table}[1][]{}{}\begin{minipage}[t]{\columnwidth}\let\pairedtablefont\experimenttablefont
\renewcommand{\experimenttablefont}{\pairedtablefont\renewcommand{\arraystretch}{\enginestretch}}\begin{table}[t]
\caption{Engine variants on Case 5: final WNS (ps), gain, and USD.}
\label{tab:abl_engine}
\centering
\experimenttablefont
\begin{tabular*}{\columnwidth}{@{\extracolsep{\fill}}lll r r r r r@{}}
\toprule
Harness & Engine & Effort & Loops & WNS & Gain & Accepted & USD \\
\midrule
Repair & n/a & n/a & n/a & $-427.4$ & n/a & n/a & n/a \\
Codex CLI & GPT-6.1 (sol) & high & 2 & $-382.7$ & $+44.7$ & 13/16 & 27.7 \\
Codex CLI & GPT-6.1 (sol) & medium & 2 & $-385.5$ & $+41.9$ & 13/16 & 31.4 \\
Codex CLI & GPT-6.1 (sol) & low & 2 & $-381.5$ & $+45.9$ & 14/16 & 28.8 \\
Codex CLI & GPT-6 (sol) & high & 2 & $-384.0$ & $+43.4$ & 7/16 & 31.7 \\
Codex CLI & GPT-6 (luna) & high & 2 & $-419.7$ & $+7.7$ & 3/13 & 0.4 \\
Kimi Code & Kimi K3.1 Pro & thinking on & 1 & $\mathbf{-376.8}$ & $\mathbf{+50.6}$ & 3/8 & 11.4 \\
Qwen Code & GLM-5.3 & service default & 1 & $-387.3$ & $+40.1$ & 2/8 & 21.4 \\
\bottomrule
\end{tabular*}
\end{table}\end{minipage}\hfill
\begin{minipage}[t]{\columnwidth}\begin{table}[!t]
\centering
\caption{Acceptance, gain over Repair, peak-to-final loss, and loop cost.}
\label{tab:loop-stats}
\experimenttablefont
\begin{tabular*}{\columnwidth}{@{\extracolsep{\fill}}l rrr rrr rrr rr@{}}
\toprule
 & \multicolumn{3}{c}{Accepted / 8} & \multicolumn{3}{c}{Gain (ps)} & \multicolumn{3}{c}{Peak--final loss (ps)} & \multicolumn{2}{c}{Per loop} \\
\cmidrule(lr){2-4}\cmidrule(lr){5-7}\cmidrule(lr){8-10}\cmidrule(lr){11-12}
Case & S1 & S2 & S3 & S1 & S2 & S3 & S1 & S2 & S3 & USD & Hours \\
\midrule
Case 1 & 7 & 7 & 7 & $13.6$ & $5.0$ & $27.7$ & $0.0$ & $3.7$ & $0.0$ & $23.8$ & $11.8$ \\
Case 2 & 7 & 6 & 7 & $60.8$ & $-1.6$ & $6.0$ & $0.0$ & $19.1$ & $4.8$ & $33.6$ & $12.5$ \\
Case 3 & 6 & 8 & 7 & $18.7$ & $44.1$ & $38.0$ & $5.6$ & $0.0$ & $0.0$ & $34.2$ & $13.0$ \\
Case 4 & 5 & 6 & 6 & $36.0$ & $49.0$ & $41.5$ & $4.9$ & $0.0$ & $0.0$ & $32.8$ & $14.6$ \\
Case 5 & 7 & 6 & 6 & $43.5$ & $45.9$ & $44.1$ & $0.0$ & $0.0$ & $0.0$ & $27.3$ & $12.5$ \\
Case 6 & 6 & 8 & 8 & $11.6$ & $18.8$ & $24.8$ & $10.9$ & $0.0$ & $1.4$ & $28.1$ & $12.8$ \\
Case 7 & 8 & 7 & 8 & $14.2$ & $14.7$ & $15.9$ & $0.0$ & $0.0$ & $0.0$ & $10.5$ & $5.1$ \\
Case 8 & 7 & 8 & 8 & $-5.3$ & $138.6$ & $-8.9$ & $6.4$ & $6.7$ & $8.9$ & $28.5$ & $10.8$ \\
\bottomrule
\end{tabular*}
\end{table}\end{minipage}
\endgroup
\end{table*}

\subsection{Case Study}
\Cref{fig:layout} shows where the gain comes from. In Case 4, the carry chain on Repair's mostly top-tier worst path is restructured: 13 cells, including the five that its late input ripples through, are replaced by 30 new ones, and that endpoint improves from $-272.5$ to $-164.6$\,ps; no existing cell is moved or reassigned to another tier, and the worst path moves to another multiplier.

The rewrite follows the arrival profile of its cone. The late input arrives at 636.8\,ps, while the other eleven operands arrive between 426.1 and 579.8\,ps; in the new structure it reaches the carries in parallel instead of rippling through five cells, and after rerouting the six region outputs arrive 4.8 to 137.8\,ps earlier. Within one 59-minute call, the engine screened 26 revisions, including three identity probes and one that failed equivalence, and submitted one rated at $-168.9$\,ps on the target; rerouted, the target measures $-164.6$\,ps, within 4.3\,ps of that estimate, and against its identity control the edit gains $\Delta_T=100.5$\,ps and $\Delta_W=33.0$\,ps.

\subsection{Ablation and Analysis}
\textbf{Stage ablation.} \Cref{tab:abl-stage} removes one stage at a time on Cases 4 and 5 with seeds 1 and 2. Without the arrival-profile context, the gain over Repair halves on both cases, and one seed per case stays near Repair. Without in-call tool checks, the final \wns{} stays within 3.1\,ps of \system{}, but fewer calls are accepted on Case 4 (6 vs.\ 11 of 16) at a quarter to a fifth of the USD. The context makes the gain repeatable across seeds; the checks mainly raise the acceptance rate.

\textbf{Engine variants.} \Cref{tab:abl_engine} swaps the engine on Case 5. Within Codex CLI, reasoning effort changes the final \wns{} by at most 4\,ps. Engines from other vendors under their own harnesses reach the same level through the same interface: Kimi K3.1 Pro in Kimi Code gains 50.6\,ps at 11\,USD per loop, and GLM-5.3 in Qwen Code gains 40.1\,ps although three of its eight calls end without an edit. The small GPT-6 (luna) gains 8\,ps on average, and the flow rejects what it gets wrong: one tier move that both the engine and its screen rated at $+61$\,ps measures 211\,ps worse than its identity control after reroute. Across 340 evaluated calls, including the stage ablation and these engines, 13 rejected edits would have worsened design \wns{} by 11 to 211\,ps against their identity controls, and none reached the design; no accepted edit lost more than 9.1\,ps to its control.

\subsection{Optimization Behavior and Cost}
\Cref{tab:loop-stats} expands the means into seeds and calls. Across 24 loops, 166 of 192 calls are accepted, and a loop costs 27\,USD and 11.6\,h on average. The seeds agree within 14\,ps on four cases; the widest spread is Case 8, where one seed ends $+139$\,ps above Repair and two end within 9\,ps below it (a fourth seed there gives a mean of $-141.5$\,ps). Because the output is the final accepted design, not the best one, ten loops end below their peak, six by 5.6 to 19.1\,ps.

\Cref{fig:slack-distributions} shows the effect on the endpoints. On Case 4 the worst slack gains 36\,ps while the median of the worst 500 moves by 1.3\,ps: the gain comes from rewriting the bottleneck cone, not from resizing cells across the whole design.

\Cref{fig:wns-progress} shows how the gain accumulates: the loops together reach 80\,\% of their final gain by the fourth call (75\,\% without the $+139$\,ps seed of Case 8). On Case 4, one rewrite at the second call delivers $+40.4$\,ps in all three seeds and later calls stay within 9\,ps of it, while on Case 5 the gain grows over all eight calls to $+44.5$\,ps.

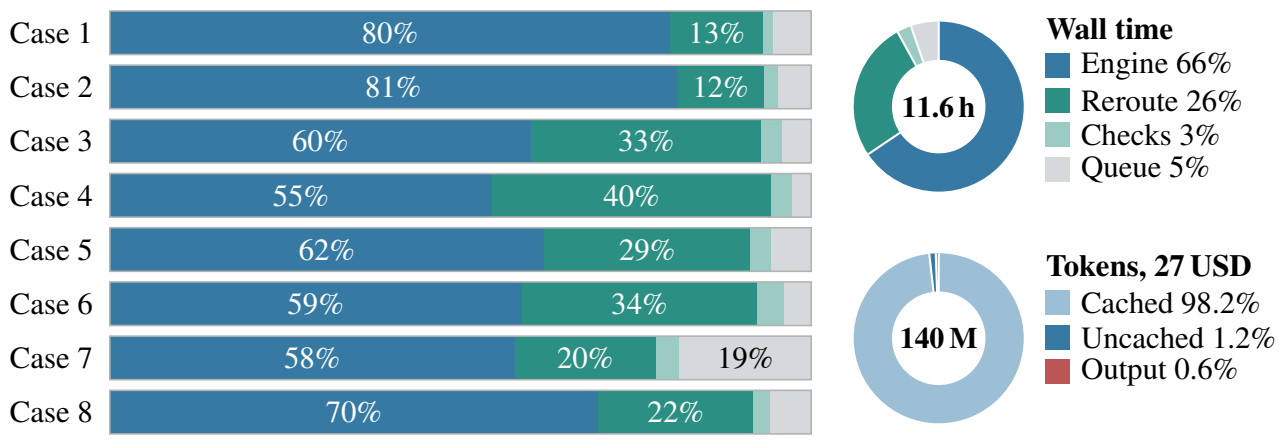
\begin{figure}[t]
\centering
\definecolor{cEngine}{HTML}{367AA4}\definecolor{cReroute}{HTML}{2C8F83}\definecolor{cChecks}{HTML}{9CCBC3}\definecolor{cQueue}{HTML}{D5D9DC}\definecolor{cCached}{HTML}{9DBFD6}\definecolor{cUncached}{HTML}{367AA4}\definecolor{cOutput}{HTML}{BA5653}\begin{tikzpicture}[font=\fontsize{5.8}{6.8}\selectfont]
\node[anchor=east,inner sep=0pt] at (22.0pt,75.50pt) {Case 1};
\fill[cEngine] (25.00pt,71.40pt) rectangle (130.53pt,79.60pt);
\node[text=white,inner sep=0pt] at (77.76pt,75.50pt) {80\%};
\fill[cReroute] (130.53pt,71.40pt) rectangle (147.97pt,79.60pt);
\node[text=white,inner sep=0pt] at (139.25pt,75.50pt) {13\%};
\fill[cChecks] (147.97pt,71.40pt) rectangle (149.85pt,79.60pt);
\fill[cQueue] (149.85pt,71.40pt) rectangle (157.00pt,79.60pt);
\draw[gray!60,line width=.3pt] (25.00pt,71.40pt) rectangle (157.00pt,79.60pt);
\node[anchor=east,inner sep=0pt] at (22.0pt,65.30pt) {Case 2};
\fill[cEngine] (25.00pt,61.20pt) rectangle (131.72pt,69.40pt);
\node[text=white,inner sep=0pt] at (78.36pt,65.30pt) {81\%};
\fill[cReroute] (131.72pt,61.20pt) rectangle (148.19pt,69.40pt);
\node[text=white,inner sep=0pt] at (139.95pt,65.30pt) {12\%};
\fill[cChecks] (148.19pt,61.20pt) rectangle (150.83pt,69.40pt);
\fill[cQueue] (150.83pt,61.20pt) rectangle (157.00pt,69.40pt);
\draw[gray!60,line width=.3pt] (25.00pt,61.20pt) rectangle (157.00pt,69.40pt);
\node[anchor=east,inner sep=0pt] at (22.0pt,55.10pt) {Case 3};
\fill[cEngine] (25.00pt,51.00pt) rectangle (104.31pt,59.20pt);
\node[text=white,inner sep=0pt] at (64.65pt,55.10pt) {60\%};
\fill[cReroute] (104.31pt,51.00pt) rectangle (147.65pt,59.20pt);
\node[text=white,inner sep=0pt] at (125.98pt,55.10pt) {33\%};
\fill[cChecks] (147.65pt,51.00pt) rectangle (151.63pt,59.20pt);
\fill[cQueue] (151.63pt,51.00pt) rectangle (157.00pt,59.20pt);
\draw[gray!60,line width=.3pt] (25.00pt,51.00pt) rectangle (157.00pt,59.20pt);
\node[anchor=east,inner sep=0pt] at (22.0pt,44.90pt) {Case 4};
\fill[cEngine] (25.00pt,40.80pt) rectangle (96.97pt,49.00pt);
\node[text=white,inner sep=0pt] at (60.98pt,44.90pt) {55\%};
\fill[cReroute] (96.97pt,40.80pt) rectangle (149.44pt,49.00pt);
\node[text=white,inner sep=0pt] at (123.20pt,44.90pt) {40\%};
\fill[cChecks] (149.44pt,40.80pt) rectangle (153.39pt,49.00pt);
\fill[cQueue] (153.39pt,40.80pt) rectangle (157.00pt,49.00pt);
\draw[gray!60,line width=.3pt] (25.00pt,40.80pt) rectangle (157.00pt,49.00pt);
\node[anchor=east,inner sep=0pt] at (22.0pt,34.70pt) {Case 5};
\fill[cEngine] (25.00pt,30.60pt) rectangle (106.73pt,38.80pt);
\node[text=white,inner sep=0pt] at (65.87pt,34.70pt) {62\%};
\fill[cReroute] (106.73pt,30.60pt) rectangle (145.58pt,38.80pt);
\node[text=white,inner sep=0pt] at (126.16pt,34.70pt) {29\%};
\fill[cChecks] (145.58pt,30.60pt) rectangle (149.57pt,38.80pt);
\fill[cQueue] (149.57pt,30.60pt) rectangle (157.00pt,38.80pt);
\draw[gray!60,line width=.3pt] (25.00pt,30.60pt) rectangle (157.00pt,38.80pt);
\node[anchor=east,inner sep=0pt] at (22.0pt,24.50pt) {Case 6};
\fill[cEngine] (25.00pt,20.40pt) rectangle (102.54pt,28.60pt);
\node[text=white,inner sep=0pt] at (63.77pt,24.50pt) {59\%};
\fill[cReroute] (102.54pt,20.40pt) rectangle (146.85pt,28.60pt);
\node[text=white,inner sep=0pt] at (124.69pt,24.50pt) {34\%};
\fill[cChecks] (146.85pt,20.40pt) rectangle (151.92pt,28.60pt);
\fill[cQueue] (151.92pt,20.40pt) rectangle (157.00pt,28.60pt);
\draw[gray!60,line width=.3pt] (25.00pt,20.40pt) rectangle (157.00pt,28.60pt);
\node[anchor=east,inner sep=0pt] at (22.0pt,14.30pt) {Case 7};
\fill[cEngine] (25.00pt,10.20pt) rectangle (101.25pt,18.40pt);
\node[text=white,inner sep=0pt] at (63.12pt,14.30pt) {58\%};
\fill[cReroute] (101.25pt,10.20pt) rectangle (127.75pt,18.40pt);
\node[text=white,inner sep=0pt] at (114.50pt,14.30pt) {20\%};
\fill[cChecks] (127.75pt,10.20pt) rectangle (132.21pt,18.40pt);
\fill[cQueue] (132.21pt,10.20pt) rectangle (157.00pt,18.40pt);
\node[text=black,inner sep=0pt] at (144.60pt,14.30pt) {19\%};
\draw[gray!60,line width=.3pt] (25.00pt,10.20pt) rectangle (157.00pt,18.40pt);
\node[anchor=east,inner sep=0pt] at (22.0pt,4.10pt) {Case 8};
\fill[cEngine] (25.00pt,0.00pt) rectangle (116.93pt,8.20pt);
\node[text=white,inner sep=0pt] at (70.97pt,4.10pt) {70\%};
\fill[cReroute] (116.93pt,0.00pt) rectangle (146.14pt,8.20pt);
\node[text=white,inner sep=0pt] at (131.53pt,4.10pt) {22\%};
\fill[cChecks] (146.14pt,0.00pt) rectangle (149.37pt,8.20pt);
\fill[cQueue] (149.37pt,0.00pt) rectangle (157.00pt,8.20pt);
\draw[gray!60,line width=.3pt] (25.00pt,0.00pt) rectangle (157.00pt,8.20pt);
\fill[cEngine] (181.00pt,61.60pt) -- +(90.00:16.0pt) arc[start angle=90.00,end angle=-145.98,radius=16.0pt] -- cycle;
\fill[cReroute] (181.00pt,61.60pt) -- +(-145.98:16.0pt) arc[start angle=-145.98,end angle=-241.09,radius=16.0pt] -- cycle;
\fill[cChecks] (181.00pt,61.60pt) -- +(-241.09:16.0pt) arc[start angle=-241.09,end angle=-250.96,radius=16.0pt] -- cycle;
\fill[cQueue] (181.00pt,61.60pt) -- +(-250.96:16.0pt) arc[start angle=-250.96,end angle=-270.00,radius=16.0pt] -- cycle;
\draw[white,line width=.4pt] (181.00pt,61.60pt) -- +(90.00:16.0pt);
\draw[white,line width=.4pt] (181.00pt,61.60pt) -- +(-145.98:16.0pt);
\draw[white,line width=.4pt] (181.00pt,61.60pt) -- +(-241.09:16.0pt);
\draw[white,line width=.4pt] (181.00pt,61.60pt) -- +(-250.96:16.0pt);
\fill[white] (181.00pt,61.60pt) circle (8.8pt);
\node[inner sep=0pt,font=\fontsize{5.6}{6.4}\selectfont\bfseries] at (181.00pt,61.60pt) {11.6\,h};
\node[anchor=north west,inner sep=0pt,font=\fontsize{5.8}{6.8}\selectfont\bfseries] at (201.00pt,78.60pt) {Wall time};
\fill[cEngine] (201.00pt,67.00pt) rectangle (205.60pt,71.60pt);
\node[anchor=west,inner sep=0pt] at (207.60pt,69.30pt) {Engine 66\%};
\fill[cReroute] (201.00pt,60.50pt) rectangle (205.60pt,65.10pt);
\node[anchor=west,inner sep=0pt] at (207.60pt,62.80pt) {Reroute 26\%};
\fill[cChecks] (201.00pt,54.00pt) rectangle (205.60pt,58.60pt);
\node[anchor=west,inner sep=0pt] at (207.60pt,56.30pt) {Checks 3\%};
\fill[cQueue] (201.00pt,47.50pt) rectangle (205.60pt,52.10pt);
\node[anchor=west,inner sep=0pt] at (207.60pt,49.80pt) {Queue 5\%};
\fill[cCached] (181.00pt,18.00pt) -- +(90.00:16.0pt) arc[start angle=90.00,end angle=-263.61,radius=16.0pt] -- cycle;
\fill[cUncached] (181.00pt,18.00pt) -- +(-263.61:16.0pt) arc[start angle=-263.61,end angle=-268.01,radius=16.0pt] -- cycle;
\fill[cOutput] (181.00pt,18.00pt) -- +(-268.01:16.0pt) arc[start angle=-268.01,end angle=-270.00,radius=16.0pt] -- cycle;
\draw[white,line width=.4pt] (181.00pt,18.00pt) -- +(90.00:16.0pt);
\draw[white,line width=.4pt] (181.00pt,18.00pt) -- +(-263.61:16.0pt);
\draw[white,line width=.4pt] (181.00pt,18.00pt) -- +(-268.01:16.0pt);
\fill[white] (181.00pt,18.00pt) circle (8.8pt);
\node[inner sep=0pt,font=\fontsize{5.6}{6.4}\selectfont\bfseries] at (181.00pt,18.00pt) {140\,M};
\node[anchor=north west,inner sep=0pt,font=\fontsize{5.8}{6.8}\selectfont\bfseries] at (201.00pt,34.00pt) {Tokens, 27\,USD};
\fill[cCached] (201.00pt,22.40pt) rectangle (205.60pt,27.00pt);
\node[anchor=west,inner sep=0pt] at (207.60pt,24.70pt) {Cached 98.2\%};
\fill[cUncached] (201.00pt,15.90pt) rectangle (205.60pt,20.50pt);
\node[anchor=west,inner sep=0pt] at (207.60pt,18.20pt) {Uncached 1.2\%};
\fill[cOutput] (201.00pt,9.40pt) rectangle (205.60pt,14.00pt);
\node[anchor=west,inner sep=0pt] at (207.60pt,11.70pt) {Output 0.6\%};
\end{tikzpicture}
\space
\caption{Cost of one loop (mean of three seeds): share of wall time by component per case (left), and the mean wall time and tokens of a loop (right).}
\label{fig:cost}
\end{figure}

\textbf{Cost.} \Cref{fig:cost} breaks down a loop. The engine accounts for 66\,\% of the wall time and the evaluator's reroutes for 26\,\%. Of the 140\,M tokens per loop, 98\,\% are cached context.

\section{Conclusion}
We presented \system{}, in which the timing-closure tool builds an arrival-profile context, invokes an LLM-based agentic engine for local restructuring, and accepts an edit only after identity-controlled signoff. Across eight routed 3D cases in two technologies, it improves the worst slack beyond post-route repair on every case, by up to 45\,ps, and the maximum frequency by up to 5.0\,\%, where OpenROAD's restructuring degrades timing.

\section*{Content Generated by AI}
OpenAI Codex and Anthropic Claude Code assisted with language polishing of the manuscript.
The authors made all research decisions and take full responsibility for the manuscript.
The LLMs evaluated in the timing-closure experiments are documented in \Cref{subsec:exp-setup}.

\end{document}